\documentclass[aps,prl,reprint,superscriptaddress,floatfix,amsmath,amssymb,nofootinbib]{revtex4-2}
\usepackage[T1]{fontenc}
\usepackage{graphicx}
\usepackage{microtype}
\usepackage{xcolor}
\usepackage{tikz}
\usetikzlibrary{arrows.meta}
\usepackage[hidelinks]{hyperref}
\hypersetup{colorlinks=true,
    linkcolor=blue!60!black,
    citecolor=blue!60!black,
    urlcolor=blue!60!black,
  pdftitle={Soft Parton Showers as Open Quantum Systems with a Growing Tensor Network},
  pdfauthor={Simon Plätzer, Michael Spannowsky, Simon Williams}
}
\usepackage{orcidlink}

\newcommand{\kitp}{Institute for Theoretical Physics, Campus S\"ud, Karlsruhe Institute of Technology (KIT), D-76128 Karlsruhe, Germany}
\newcommand{\kitq}{Institute for Quantum Materials and Technologies, Karlsruhe Institute of Technology, 76131 Karlsruhe, Germany}

\definecolor{ink}{HTML}{121317}
\definecolor{sea}{HTML}{648FFF}
\definecolor{rust}{HTML}{FE6100}
\definecolor{gluonfill}{HTML}{DCE6FF}
\definecolor{figgrid}{HTML}{DFE2E7}
\definecolor{figmuted}{HTML}{484C54}

\begin{document}
\hfill SI-HEP-2026-35

\title{Soft Parton Showers as Open Quantum Systems with a Growing Tensor Network}
\author{Simon Pl\"atzer\,\orcidlink{0000-0002-7616-4103}}
\affiliation{Theoretische Physik 1, Center for Particle Physics Siegen, and Cluster of Excellence “Color meets Flavor,”
Universit\"at Siegen, 57068 Siegen, Germany}
\author{Michael Spannowsky\,\orcidlink{0000-0002-8362-0576}}
\affiliation{\kitp}
\affiliation{\kitq}
\author{Simon Williams\,\orcidlink{0000-0001-8540-0780}\,}
\affiliation{\kitp}
\affiliation{\kitq}
\begin{abstract}
Predictions for collider observables dominated by large-angle soft gluon emission require evolution at the amplitude level, which governs density operators in colour space instead of classical probabilities. We show how averaging over shower histories yields a Lindblad equation for the colour density at leading soft accuracy. We represent the colour amplitude along each history by a tensor network that grows as gluons are emitted. We discuss the bond dimensions linking partonic subsystems, how helicity information can be leveraged to simplify correlations, as well as the impact of gluon ordering in the growing tensor network. We generate successive emissions directly from the evolving matrix product state and compare the resulting multiplicity distribution with an independent solution of the colour density equation. We also compare with earlier Langevin and CVolver results, respectively.
\end{abstract}
\maketitle

Consider the energy deposited between two jets in an electron--positron collision. A gluon inside either jet contributes nothing directly to this measurement. It can, however, radiate a softer gluon into the gap~\cite{dasgupta,bms}, and the amplitude for doing so interferes with those for emission from the other partons. In three-jet $Z$ decays, for instance, DELPHI observed a suppression of the soft particle yield perpendicular to the event plane consistent with destructive colour interference~\cite{delphi}.

A parton shower builds up the event one emission at a time, and can be used to predict the leading contributions to jet veto observables using soft gluon evolution at the amplitude level. In the limit of many colours, neighbouring partons along a colour string radiate as dipoles, and interferences outside dipoles are suppressed. In quantum chromodynamics (QCD) the number of colours is $N_c=3$, and different ways of connecting the partons interfere. Corrections to splitting probabilities and insertions of colour operators recover part of this interference~\cite{nagyinterference,nagyinsertions,herwigcolour}. At amplitude level the same colour state determines both the radiation pattern and the virtual evolution between emissions~\cite{angles,branching}, which mixes colour states. The CVolver simulation has used this approach to predict jet vetoes and the angular distribution of the hardest soft gluon outside four jets~\cite{cvolverfirst,cvolver}. The difficulty in realising this implementation is two-fold: on the one hand, the virtual evolution for large colour spaces is difficult to achieve. On the other hand it lies in carrying the colour state from one emission to the next. Each gluon hereby increases the number of components in a partonic colour basis eightfold. Even a basis of independent singlets~\cite{multiplets} has over six billion elements for a quark, an antiquark and fifteen gluons. Chargeishvili~\cite{chargeishvili} treated virtual evolution exactly for up to fifteen gluons and studied real emissions outside a veto region. A separate tensor-network calculation in that work showed how an angular hierarchy facilitates compression at fixed multiplicity. In a shower each emission enlarges the state and introduces a new source of radiation.

We formulate the soft gluon shower in full colour as an open quantum system. Each emission is a quantum jump that adds a site to a chain of tensors representing the colour amplitude. Neither the position of the new site nor the basis in which we sample the gluon's unobserved polarisation affects the exact spin-summed prediction,  but it determines how much colour information survives compression. In our two-jet example, two orderings give identical weights through four emissions yet predict markedly different rates for the fifth. The next gluon probes the surviving colour correlations.

Throughout, we work in the soft approximation such that gluons are considered to be strongly ordered in energy. We work to leading soft accuracy for massless partons and neglect recoil and hard collinear splittings.


\paragraph{Quantum trajectories.}

The colour charges of a quark and antiquark act with opposite signs on a singlet, so the emission rate is proportional to the squared \emph{difference} of their radiation currents. For several partons the interference terms depend on their pairwise colour correlations. For $n-1$ partons of momenta $q_i$ and colour generators $T_i^a$, a gluon of momentum $k$ and transverse polarisation $\epsilon_\lambda$ is created by the soft current~\cite{softcurrent,angles,branching}
\begin{equation}
 \mathbf E_n(k,\lambda)=\sum_{a=1}^{d_A}\sum_{i=1}^{n-1} j_i^\lambda T_i^a \otimes |a\rangle_g~,\quad j_i^\lambda=\frac{q_i\cdot\epsilon_\lambda^*(k)}{q_i\cdot k}~.
 \label{eq:current}
\end{equation}
All $n-1$ emitters contribute to a single $n$-parton amplitude. The generator $T_i^a$ acts on the existing parton $i$. The current $\mathbf E_n$ adds a gluon with momentum $q_n=k$. Its colour index $a=1,\ldots,d_A$, with $d_A=N_c^2-1$, remains open because the gluon can itself radiate.

As $t$ increases towards softer scales, the amplitude evolves at fixed momenta between emissions. The no-emission propagator for an infinitesimal interval is
\begin{equation}
\begin{aligned}
 \mathbf V_n(t+\mathrm dt,t)&=\mathbf 1+\mathrm dt\,\mathbf\Gamma_n
                  +O(\mathrm dt^2),\\
 \mathbf\Gamma_n&=-i\mathbf H_n-\tfrac12\mathbf K_n,\\
 \mathbf K_n&=\int\mathrm d\Pi_t(k)\sum_\lambda
       \mathbf E_{n+1}^\dagger\mathbf E_{n+1}.
 \end{aligned}
 \label{eq:virtual}
\end{equation}
The Hermitian operator $\mathbf H_n$ generates colour phases. The positive phase-space measure $\mathrm d\Pi_t(k)$ per unit $t$ includes the coupling and imposes a common resolution on the entire current. Starting from a normalised state $|\psi_n\rangle$ at $t_0$, the squared norm of $|\phi_n(t)\rangle=\mathbf V_n(t,t_0)|\psi_n\rangle$ gives the no-emission probability $S_n(t)$.

The next emission has time density $-\partial_t S_n$. At the sampled time, the probability for $(k,\lambda)$ is proportional to
$\mathrm d\Pi_t(k)\|\mathbf E_{n+1}(k,\lambda) |\widehat\phi_n(t)\rangle\|^2$, where $|\widehat\phi_n\rangle=|\phi_n\rangle/\sqrt{S_n}$. Appendix~\ref{sm:density} shows how averaging the normalised projectors for both outcomes over quantum trajectories~\cite{quantumjumps,daleytraj,daleyreview} yields the Lindblad equation for the colour density~\cite{neill}. We iterate the single-gluon current here. This form of the evolution equation persists at higher orders~\cite{platzerevolution}.


\paragraph{Colour correlations across a bond.}

\begin{figure}[tbp]
\centering
\begin{tikzpicture}[x=1cm,y=1cm,draw=ink,text=ink,
 every node/.style={inner sep=1pt,font=\sffamily\footnotesize},
 leg/.style={line width=.7pt},
 site/.style={draw=ink,fill=white,minimum width=5.7mm,minimum height=4.4mm,
              line width=.65pt,font=\small},
 vec/.style={-{Stealth[length=1.6mm]},thick}]
 \node at (1.02,3.83) {Dipole currents};
 \draw[ink!60] (.45,1.94)--(.45,2.13)--(.26,2.13);
 \draw[vec] (.26,1.94)--(.26,3.18) node[above] {$v_L$};
 \draw[vec] (.26,1.94)--(1.50,1.94) node[right] {$v_R$};
 \draw[ink!22] (2.18,1.76)--(2.18,3.95);
 \node at (3.23,3.83) {$L$};
 \node at (7.10,3.83) {$R$};
 \foreach \h in {3.15,2.03} {
   \draw[leg] (2.70,\h)--(7.63,\h);
   \foreach \x/\q in {2.70/q,3.76/\bar q,6.57/q,7.63/\bar q}{
     \draw[leg] (\x,\h)--++(0,.47);
     \node[site] at (\x,\h) {$\q$};
   }
 }
 \draw[rust,line width=.9pt,densely dashed] (4.58,3.63)--(4.58,1.65);
 \node[text=rust!72!ink] at (4.58,3.83) {cut};
 \draw[vec,sea] (5.54,3.10)--(5.54,2.58)
    node[midway,right=1pt,text=ink] {$\mathbf E_5$};
 \draw[leg,draw=sea] (5.54,2.03)--++(0,.45) node[left=1pt,text=ink] {$a$};
 \node[site,draw=sea,fill=gluonfill,text=ink,very thick] at (5.54,2.03) {$g$};
 \draw[ink!40,line width=.45pt] (0,1.58)--(8.02,1.58);
 \node[anchor=west] at (0,1.28) {Polarisation};
 \node at (4.47,1.28) {Squared Schmidt coefficients};
 \node at (7.62,1.28) {Rank};
 \foreach \h/\p/\r in {.78/Circular/9,.22/Linear/1}{
   \node[anchor=west] at (0,\h) {\p};
   \node[font=\sffamily\bfseries\small] at (7.62,\h) {\r};
 }
 \fill[sea] (2.01,.57) rectangle (4.47,.99);
 \fill[sea] (2.01,.01) rectangle (6.93,.43);
 \fill[rust!25] (4.47,.57) rectangle (6.93,.99);
 \foreach \i in {1,...,7} \draw[rust,line width=.48pt] ({4.47+.3075*\i},.57)--++(0,.42);
 \node[text=white] at (3.24,.78) {$1/2$};
 \node[text=white] at (4.47,.22) {$1$};
\end{tikzpicture}
\caption{Emission from two singlet dipoles with perpendicular transverse currents of equal magnitude. Vertical legs carry colour indices. Circular polarisation couples to both dipoles, giving one weight $1/2$ and eight of $1/16$ across the cut. For linear polarisation along $v_R$, only $R$ radiates. Placing the gluon on that side leaves the bond at rank one.}
\label{fig:chain}
\end{figure}
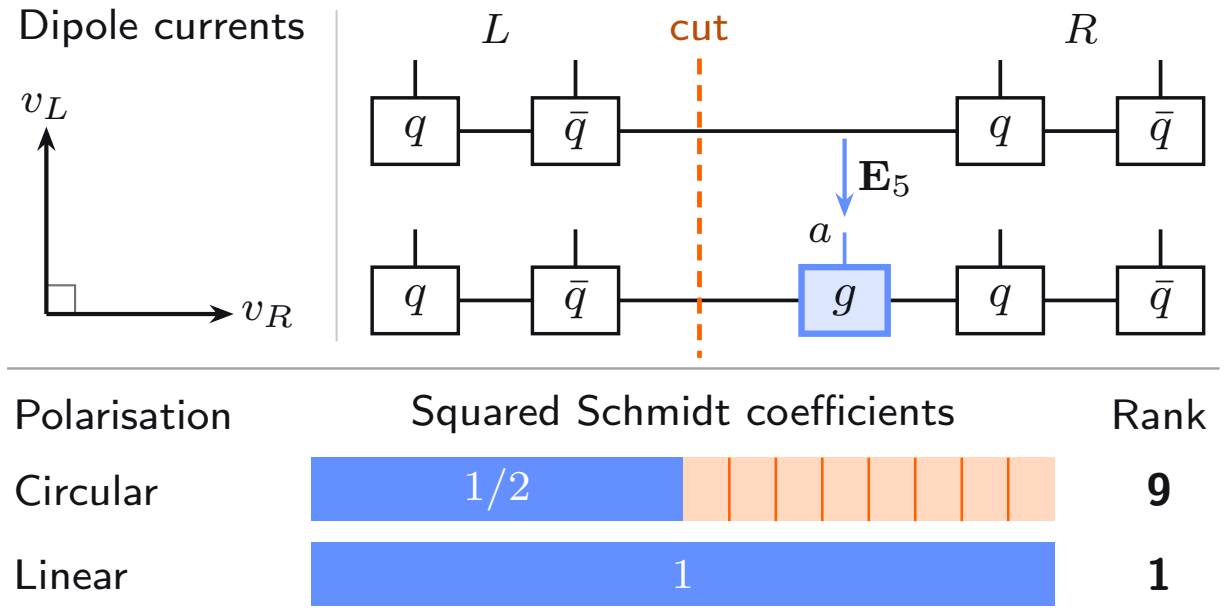

We describe the partonic ensemble by matrix product states (MPS), where each parton occupies one site of the chain in Fig.~\ref{fig:chain}. For specified colours $c_i$ the amplitude is the matrix product $M_1^{c_1}\cdots M_n^{c_n}$, with vectors at the first and last factor. The index shared by neighbouring matrices (which we suppress for readability) is called a bond. An MPS contains, as a special case, the multiplet \cite{multiplets} and colour flow basis. At fixed maximum bond dimension $\chi_{\max}$ each gluon requires at most $8\chi_{\max}^2$ entries, so storage grows linearly with multiplicity.

A single MPS represents the colour amplitude conditional on the emissions generated so far. If the next gluon is resolved at $t_{\rm em}$, the update is
\begin{equation}
 |\psi_{n+1}(t_{\rm em}^{+})\rangle = \mathcal N\,\mathcal C_{\chi} \Big[\mathbf E_{n+1}(k,\lambda) |\widehat\phi_n(t_{\rm em}^{-})\rangle\Big]~.
 \label{eq:mps-step}
\end{equation}
Here $|\widehat\phi_n\rangle$ is the normalised state after virtual evolution up to the jump, $\mathcal C_\chi$ compresses the daughter and $\mathcal N$ normalises it. The resulting MPS is the initial state for the next virtual interval. The new gluon enters both the virtual exchanges and the sum over emitters for the next jump. Iterating Eq.~\eqref{eq:mps-step} generates a shower history.

The emission directions can be sampled continuously. An external phase-space sampler can propose a direction and polarisation and use the MPS to evaluate the differential rate relative to the proposal density. The accepted momentum enters all subsequent currents. The real emissions and $\mathbf K_n$ must use the same phase-space measure and resolution.

Cutting a bond divides the chain into blocks $L$ and $R$, where the bond index labels a left and a right colour state. The smallest number of products that reconstruct the amplitude is called the Schmidt rank~\cite{PhysRevLett.91.147902,verstraetecirac}, fixing the minimum bond dimension. In the example of two singlets in Fig.~\ref{fig:chain}, a simple product suffices, like in the colour flow basis \cite{angles}, though a different ordering {\it e.g.} with both quarks in $L$ and both antiquarks in $R$ would require a bond dimension of nine.

Emissions will preserve the order of the previous blocks. Emissions from $R$ act within that block, whereas for all emissions from $L$ only the colour index $a$ of the gluon has to cross the cut which correlates $R$ and $L$. Each product therefore gives at most $1+d_A$ products, whichever side receives the gluon. Hence
\begin{equation}
 \chi_{\rm daughter}\leq N_c^2\,\chi_{\rm parent} ~. 
  \label{eq:bound}
\end{equation}
Virtual exchanges can also entangle $L$ and $R$.
Colour correlations appear with weights
$\Omega_{ij}$ fixed by geometry and resolution, and terms in $\Omega_{ij}$ only depending on one site $i$ or $j$ will not increase the rank due to colour conservation (Appendix~\ref{sm:rank}).


\paragraph{Polarisation and entanglement.}

Across a given cut the amplitude is a matrix, with the colours in $L$ labelling its rows and those in $R$ its columns. Its singular values are the Schmidt coefficients, whose squares sum to unity for a normalised state. If we retain the largest $\chi$ coefficients, the sum of the discarded squares measures the loss at that bond. Since we evaluate the emission probability before compressing the daughter, this loss affects the subsequent evolution.

A useful freedom arises because softer gluons are insensitive to the spin of the gluon just emitted. At fixed $k$ we can therefore choose the basis in which to sample its polarisation. The sum over polarisations gives the same colour density in any basis, although the entanglement along individual trajectories can change considerably~\cite{vovkoptimal,vovk}.

An instructive example is the difference of the quark and antiquark currents in each singlet dipole, which defines a vector transverse to the gluon. Let the two vectors $v_L$ and $v_R$ have equal length and enclose an angle $\theta$. Either circular polarisation couples equally to both dipoles, so retaining one product across the bond between them costs half the squared norm. With the optimal linear basis and the gluon placed beside the dipole to which it couples more strongly, the mean loss falls to $(1-|\sin\theta|)/2$ (Appendix~\ref{sm:basis}). For perpendicular currents we simply align the two polarisations with the two currents. Each couples to one dipole alone, reducing the exact rank from nine to one (Fig.~\ref{fig:chain}).

For a general colour state we try several positions for each polarisation and choose the one that minimises the largest loss on any bond, thereby evolving the subsystems as independent as possible, using a basis that minimises the probability-weighted mean of these losses. Every placement retains the sum over \emph{all} emitters in Eq.~\eqref{eq:current}.

\begin{figure}[tbp]
\centering
\includegraphics[width=\columnwidth]{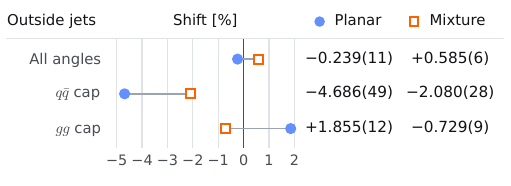}
\caption{First soft emission outside four jets. The shift is $100(R_{\rm full}/R_{\rm model}-1)$. The planar model (circles) and incoherent mixture (squares) use the same string probabilities. Parentheses give paired Monte Carlo standard errors in the last digits. Each cap extends $30^\circ$ about the pair bisector.}
\label{fig:signal}
\end{figure}

\begin{figure*}[t]
\centering
\includegraphics[width=\textwidth]{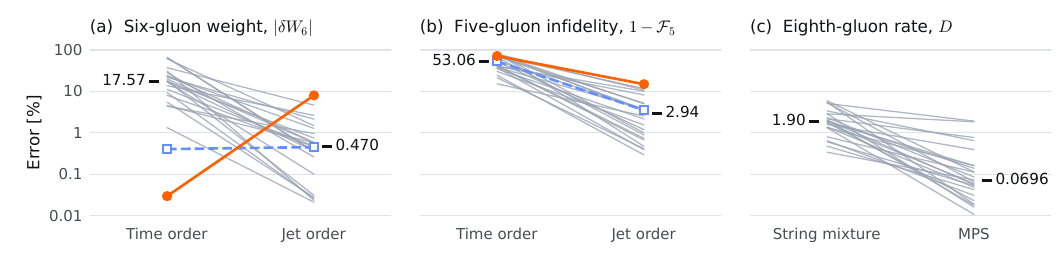}
\caption{Each line follows one history at $\chi=32$. Bars mark medians. (a) Absolute relative weight error after six emissions and (b) infidelity after five for the same 24 two-jet histories. Circles and squares mark larger weight errors despite higher fidelity in jet order. (c) Wide-angle rate error $D$ for a separate sample of 24 histories with seven emissions in one jet.}
\label{fig:geometry}
\end{figure*}

\begin{figure*}[t]
\centering
\colorlet{historylabel}{ink}%
\begin{tikzpicture}[x=1cm,y=1cm,draw=ink,text=historylabel,
 every node/.style={inner sep=1pt,font=\sffamily\footnotesize},
 parton/.style={draw=ink,fill=white,minimum width=5.1mm,
                minimum height=4.2mm,line width=.6pt},
gluon/.style={parton,draw=sea,fill=gluonfill,line width=.85pt},
 bond/.style={fill=white,inner sep=.65pt,font=\sffamily\scriptsize}]
 \node[anchor=west,font=\sffamily\bfseries\footnotesize] at (0,3.98)
   {(a) One generated shower history};
 \node at (.68,3.46) {$t$};
 \node at (2.00,3.46) {Cell};
 \node at (6.14,3.46) {Colour amplitude};
 \draw[ink!40] (0,3.245)--(9.63,3.245);
 \foreach \y/\tm/\cell/\m/\bonds in {
    2.85/0/--/0/{3,1,3},
    2.18/0.00439/2/1/{3,9,24,8},
    1.51/0.03025/0/2/{3,9,24,9,8},
    0.84/0.05999/3/3/{3,9,12,17,18,8}}{
   \node at (.68,\y) {$\tm$};
   \node at (2.00,\y) {\cell};
   \begin{scope}[shift={(2.93,\y)}]
    \foreach \b [count=\i from 0] in \bonds {
      \draw[line width=.6pt] ({1.07*\i},0)--++(1.07,0)
         node[midway,bond] {\b};
    }
    \foreach \i/\q in {0/q,1/\bar q,2/q',3/\bar q'}{
      \draw[line width=.6pt] ({1.07*\i},0)--++(0,.325);
      \node[parton] at ({1.07*\i},0) {$\q$};
    }
    \ifnum\m>0
     \foreach \j in {1,...,\m}{
       \draw[sea,line width=.6pt] ({1.07*(3+\j)},0)--++(0,.325);
       \node[gluon] at ({1.07*(3+\j)},0) {$g_{\j}$};
     }
    \fi
   \end{scope}
 }
 \draw[ink!40] (0,.46)--(9.63,.46);
 \node at (.68,.14) {$0.09941$};
 \node at (2.00,.14) {1};
 \node[anchor=west,text=historylabel] at (2.65,.14)
   {All cells occupied. Evolution stops.};
 \draw[ink!30] (9.94,0)--(9.94,4.14);
 \node[anchor=west,inner sep=0pt] at (10.15,2.07) {%
   \includegraphics[width=7.6cm]{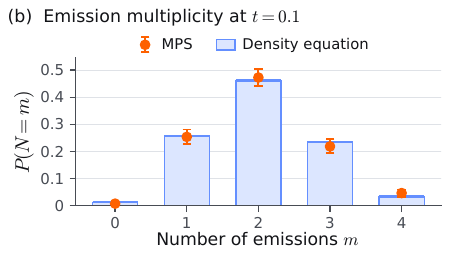}%
 };
\end{tikzpicture}%
\caption{A soft shower generated with a growing MPS on four angular cells. (a) The initial colour singlets and the MPS after each of the first three emissions. Numbers on the bonds give the retained dimensions. The fourth emission fills the last cell and terminates the history. (b) Multiplicities in 256 histories at nominal $\chi=24$ and $\Delta t=0.02$. Points show the MPS frequencies with one binomial standard error. Bars show the independent evolution of the colour density on the same grid.}
\label{fig:mps-history}
\end{figure*}
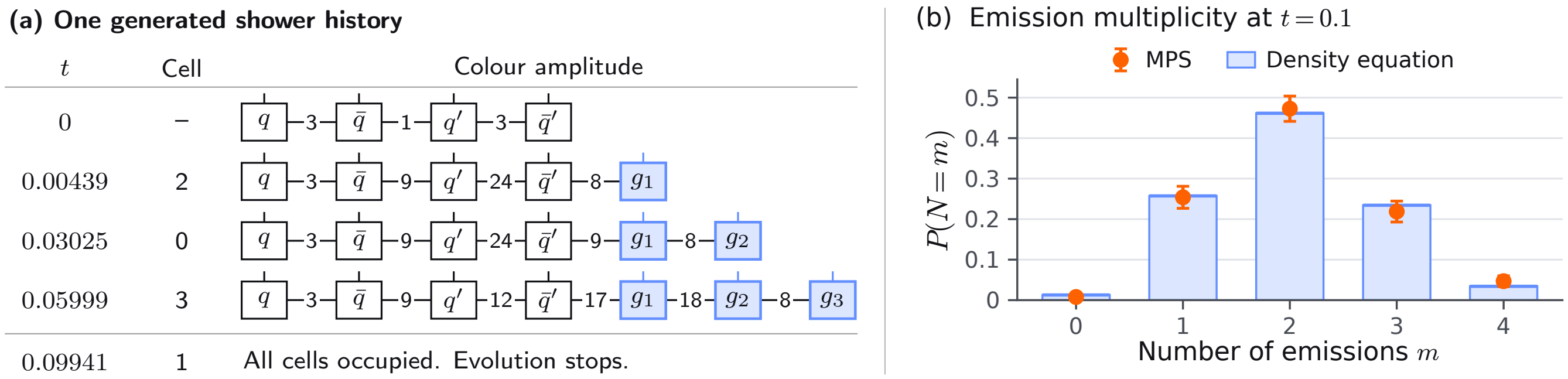


\paragraph{Numerical results.}

For the first soft emission from a four-jet state, full colour suppresses radiation in the $q\bar q$ cap and enhances it in the $gg$ cap relative to the planar shower. Relative to the incoherent mixture of the two string orderings ({\it i.e.} a configuration ignoring interference using single colour flow states), the rate is lower in both caps (Fig.~\ref{fig:signal}).

At angles large compared with the opening angle of two partons, a soft gluon couples to their total colour charge~\cite{softcurrent}. This suggests grouping partons by jet along the chain, effectively utilising QCD coherence. We vary the site order at fixed momenta and linear polarisations, omitting virtual evolution and common energy factors. Each current acts on a normalised parent. Multiplying the squared norms of the successive daughters before compression gives the real-emission weight $W$.

Starting from a $q\bar q$ singlet, let six gluons approach the two jet axes alternately. In each jet the angles decrease from $0.85$ radians in geometric progression with ratio $r=0.6$. Ordering by emission time interleaves the jets, whereas inserting each gluon beside its own jet endpoint separates them. At $\chi=32$ both orders reproduce the exact weight through four emissions to numerical precision on all 24 histories.

The fifth gluon distinguishes the two states. Its rate probes the pairwise colour correlations left by the fourth emission, weighted by the angular factors in Eq.~\eqref{eq:current}. Grouping the sites by jet reduces the median absolute relative error in this rate from $5.95\%$ to $0.099\%$. After six emissions, jet ordering reduces the error in $W$ for 22 of the 24 histories in Fig.~\ref{fig:geometry}(a). The median absolute relative error falls from 17.57\% to 0.470\%.

In both exceptions jet ordering improves the fifth and sixth rates but weakens a cancellation (Table~\ref{tab:compensation}). For the history marked by circles, time ordering underestimates the fifth rate by $20.1\%$ and overestimates the sixth by $25.1\%$, yet the weight agrees to $0.03\%$. In jet order both rates are low and the weight error reaches $8.04\%$. The fidelity $\mathcal F_5$, the squared overlap with the exact state after five emissions, rises from $28\%$ to $85\%$. The infidelity plotted in Fig.~\ref{fig:geometry}(b) falls for all 24 histories, including the two for which the weight error increases.

When all six gluons approach the antiquark, reducing $r$ from $0.8$ to $0.3$ lowers the median error in $W$ from $9.14\%$ to $0.101\%$ at $\chi=32$. At $\chi=16$ the error remains $12.74\%$ even for $r=0.3$.


\paragraph{Radiation at wide angles.}

For seven emissions we place each new gluon next to the antiquark on the chain. At $\chi=32$ the median error in $W$ is $12.05\%$ for 24 wide-angle histories and $0.111\%$ for 24 histories approaching the antiquark with $r=0.3$. We probe the latter sample with an eighth gluon at wide angles, summing over polarisations. To avoid angular cancellations (Fig.~\ref{fig:signal}), we integrate the absolute difference from the exact rate over the accepted directions and divide by the exact integrated rate.

At $\chi=16$ the median of this relative error $D$ is $7.64\%$, larger than the planar error of $3.62\%$ or the $1.90\%$ for the incoherent mixture. Doubling the bond dimension brings the median down to $0.0696\%$, as shown in Fig.~\ref{fig:geometry}(c). The MPS now predicts the radiation pattern more accurately than either string description on all 24 prescribed histories.


\paragraph{Real and virtual evolution.}

For 16 equally weighted $q\bar qgg$ configurations we include virtual exchange and follow two emissions at fixed intervals, with directions drawn from exact colour evolution. At $\chi=32$ appending both gluons in a circular polarisation basis gives a mean $D$ of $(10.36\pm1.18)\%$. Allowing insertions beside the nearest parton reduces this to $(6.22\pm0.76)\%$. With the same choice of sites, including linear bases brings the error down to $(4.29\pm0.37)\%$, a further reduction of $1.93\pm0.63$ percentage points. Together the two choices give $(0.46\pm0.23)\%$ at $\chi=64$. Here we compress the full colour tensor by a Schmidt sweep. Using the same directions in each prescription isolates the effect of compression on subsequent radiation.

In a shower the compressed state also determines when and where the next gluon is emitted. We generate a $q\bar q$ shower, veto radiation in one hemisphere and divide the pass probability by that for the hard pair alone. Counting histories reaching a fifth allowed emission as failures or successes bounds this ratio. On a 48-direction grid at logarithmic time $\tau=0.125$, compressing after real emissions at $\chi=16$ shifts the lower bound by $-0.00092\pm0.00040$, less than the exact-colour interval width of $0.00288$.

We check the uncompressed evolution independently using the colour density for the four-loop hemisphere expansion~\cite{fourloop} and Wilson lines for the resummation~\cite{hemisphere} (Appendix~\ref{sec:sm-hemisphere}, Fig.~\ref{fig:wilson}). For three resolved emissions in a fixed four-jet geometry direct density evolution reproduces the two diagonal CVolver yields~\cite{cvolver} at a pairwise cutoff of $0.01$ (Appendix~\ref{sec:sm-cvolver}, Fig.~\ref{fig:sm-cvolver}). Regulating pairs separately can violate positivity, so our trajectories use a common cut on the entire current.


\paragraph{Generating a shower with the MPS.}

To complete the colour density equation, we combine time-evolving block decimation (TEBD)~\cite{PhysRevLett.91.147902, PhysRevLett.93.040502} for the virtual evolution with stochastic real emissions that dynamically enlarge the MPS. We sample the waiting time from the total rate. At each nonterminal jump the relative rates on the evolved MPS determine the direction and polarisation.

We illustrate this starting from a two $q\bar{q}$-pair state. Figure~\ref{fig:mps-history}(a) follows one such history. The first three gluons populate cells $2$, $0$ and $3$, growing the MPS from four to seven sites. The seven-parton state determines the rate for emission into the last cell. This emission ends the shower.

The history also illustrates how the colour state affects later radiation. At the same first emission time and direction, the two linear polarisations give different daughter states. Cell 3 then accounts for $6.41\%$ or $8.09\%$ of the instantaneous rate for the second emission.

Of the 256 histories in Fig.~\ref{fig:mps-history}(b) at nominal $\chi=24$ and $\Delta t=0.02$, 68 reach at least three emissions by $t=0.1$. The panel compares the multiplicities with the independent density calculation. The error bars are statistical. Appendix~\ref{app:mps-grid} discusses truncation and the finite time step.


\paragraph{From inside a jet to the gap.}

In the four-jet system of Fig.~\ref{fig:signal}, radiation inside the cones can change the colour state before any gluon reaches the gap. We ask how often the first gluon outside the cones enters the quark-pair cap within four emissions. On a 256-direction grid at $t_{\max}=(\alpha_s/\pi)\ln(E_{\max}/E_{\min})=0.03$, full colour lowers this probability by $(5.10\pm0.09)\%$ relative to the planar shower with physical $C_F$. In full colour, $(17.34\pm0.22)\%$ of this probability comes from histories in which at least one gluon is emitted inside a jet before the first out-of-cone emission.

On an independent hard sample we compress after each in-cone emission, keeping virtual evolution exact. Retaining four colour multiplets per bond raises this probability by $(0.74\pm0.04)\%$ relative to exact colour. With eight the shift falls to \mbox{$(0.0129\pm0.0016)\%$}. Eight multiplets suffice for the first two daughters, so only events in which the fourth gluon is the first outside the jets contribute to this residual bias.


\paragraph{Cost at high multiplicity.}

Exact evolution is about twice as fast for this probability and, with precomputed operators, also faster for seven prescribed wide-angle emissions. For six longer histories in which the gluons approach the two jet axes alternately, we order the sites by the final geometry. At 17 partons the exact calculation sums over six billion singlet coefficients in blocks. Including all preceding insertions, it takes a median $862$~s compared with $278$~s for the MPS at $\chi=256$ on one CPU thread (Table~\ref{tab:cost}).

These timings apply to prescribed real emissions in the two implementations. At 17 partons the median error in $W$ is $0.364\%$, yet that in the rate averaged over two fixed directions is about $5.3\%$. Comparing showers at fixed accuracy for a collider observable also requires the distribution of generated histories.


\paragraph{Conclusion.}

We generate a full-colour soft shower by evolving the colour amplitude as a growing matrix product state. Each gluon added to the chain contributes to both the virtual evolution and the rate for the next emission. In the benchmark of Fig.~\ref{fig:mps-history}, the resulting multiplicity distribution is consistent with an independent solution of the colour density equation.

At fixed bond dimension, the ordering of the partons and the choice of polarisation basis can improve the prediction for the next emission. In four of the six prescribed 17-parton histories at $\chi=256$, the real-emission weight agrees with the exact result to within $1\%$, yet the rate for the next gluon, averaged over two directions, differs from the reference by more than $4\%$. The next emission thus probes colour correlations that the accumulated weight alone cannot resolve.

\paragraph{Acknowledgements}
We used OpenAI Codex to assist with drafting and revising the text, preparing figures from the numerical results and checking the manuscript. SP wants to thank Jeff Forshaw for year-long collaboration and inspiring discussions about colour evolution. Part of this work has been supported by the Deutsche Forschungsgemeinschaft (DFG, German Research Foundation) under Germany’s Excellence Strategy -- EXC3107–Project-ID533766364.

\paragraph{Data availability.}
The companion archive contains code, inputs, random seeds and numerical results.

\bibliographystyle{apsrev4-2}
\bibliography{refs}{}

\clearpage


\setcounter{secnumdepth}{1}
\appendix


\section{From shower histories to the colour density}
\label{sm:density}

At multiplicity $n$ the colour density $\mathbf A_n$ is the mean normalised colour projector (density operator) of the histories with $n$ partons, weighted by the probability of that multiplicity. For a mixed hard state the average includes a draw from a pure-state decomposition with the corresponding statistical weights.

The parton species and momenta in emission order label the blocks of $\mathbf A_n$, irrespective of the site order. The colour generator ${\mathbf T}_i^a$ acts only on leg $i$. The corresponding map that adds an adjoint colour index is
\begin{equation}
{\mathbf T}_i |\psi\rangle = \sum_{a=1}^{d_A} {\mathbf T}_i^a |\psi\rangle\otimes |a\rangle_g ~.
\end{equation}
Its matrix elements are given by the ${\rm SU}(3)$ generators in the representation $R(i)$ of parton $i$,
\begin{equation}
    ({}_i\langle b|\otimes {}_g\langle a|){\mathbf T}_i|c\rangle_i =
    \big(t_{R(i)}^a\big)_{bc} ~.
\end{equation}
For outgoing quarks, antiquarks and gluons our Hermitian generators satisfy
\begin{equation}
 \operatorname{tr}(t_F^at_F^b)=\tfrac12\delta^{ab},\, t_{\bar F}^a=-(t_F^a)^T,\, (t_{\rm Adj}^a)_{bc}=-if^{abc}~.
\end{equation}
Virtual exchange acts within each block, whereas emission transfers probability between sectors. Suppressing the parent momentum labels, the Lindblad equation on their direct sum reads
\begin{equation}
 \begin{aligned}
 \partial_t\mathbf A_n={}&\mathbf\Gamma_n\mathbf A_n
                 +\mathbf A_n\mathbf\Gamma_n^\dagger\\
 &+\sum_\lambda
 \mathbf E_n(q_{n},\lambda)\mathbf A_{n-1}\mathbf E_n^\dagger(q_{n},\lambda)~.
 \end{aligned}
 \label{eq:polarised_evolution}
\end{equation}
The gain enters the block with $q_n$ appended to the parent record and vanishes at the lowest multiplicity. Its trace, summed over these blocks, is $\operatorname{Tr}(\mathbf K_{n-1}\mathbf A_{n-1})$, precisely the loss from $n-1$. The radiative cuts contributing to the evolution therefore preserve the trace of the density operator.

Between emissions Eq.~\eqref{eq:virtual} gives the ordered exponential
\begin{equation}
 \mathbf V_n(t,t_0)=\mathcal T\exp\!\left[
    \int_{t_0}^{t}\mathrm ds\,\mathbf\Gamma_n(s)\right]~.
 \label{eq:colour-propagator}
\end{equation}
For a single emission at $t_0<t_1<t_2$ the colour amplitude at $t_2$ is proportional to
\begin{equation}
 \mathbf V_{n+1}(t_2,t_1)\,
 \mathbf E_{n+1}(k,\lambda)\,\mathbf V_n(t_1,t_0)
 |\psi_n(t_0)\rangle~.
 \label{eq:one-emission-history}
\end{equation}
The second virtual interval includes colour exchange with the emitted gluon.

For a normalised initial ket $|\psi_n(t_0)\rangle$, let $|\phi_n(t)\rangle=\mathbf V_n(t,t_0)|\psi_n(t_0)\rangle$.The probability of no emission up to $t$ is $S_n=\langle\phi_n|\phi_n\rangle$. Given survival, the state is $|\widehat\phi_n\rangle=|\phi_n\rangle/\sqrt{S_n}$ and the emission rate follows from
\begin{equation}
 \begin{aligned}
 -\partial_t\ln S_n&=\langle\widehat\phi_n|\mathbf K_n|\widehat\phi_n\rangle
                \equiv R_n(t)~,\\
S_n(t)&{}=\exp\!\left[-\int_{t_0}^t R_n(s)\,\mathrm ds\right]~.
 \end{aligned}
 \label{eq:survival-colour}
\end{equation}
The differential probability for the next emission is
\begin{equation}
 \begin{aligned}
 \mathrm d\mathcal P_{n+1}
 &=\mathrm dt\,\mathrm d\Pi_t(k)\,
 \big\|\mathbf E_{n+1}(k,\lambda)|\phi_n(t)\rangle\big\|^2\\
 &=S_n(t)\,\mathrm dt\,\mathrm d\Pi_t(k)\,
 \big\|\mathbf E_{n+1}(k,\lambda)|\widehat\phi_n(t)\rangle\big\|^2~.
 \end{aligned}
 \label{eq:next-emission}
\end{equation}
We draw $u$ uniformly on $(0,1)$ and solve $S_n(t)=u$ for the emission time. At fixed $t$ the Sudakov factor is common to all channels and cancels in the relative probabilities for $(k,\lambda)$. If the infrared cutoff precedes the sampled jump, the history ends.

For a parent that has survived to $t$, the conditional probability for this emission is $\mathrm d\mathcal P_{n+1}/S_n(t)$. Weighting the daughter projector by this probability cancels its normalisation factor, yielding the gain in Eq.~\eqref{eq:polarised_evolution} at $n+1$ after averaging. If no emission occurs in $\mathrm dt$, the same cancellation leaves $\mathbf V_n P\mathbf V_n^\dagger$, where $P=|\widehat\phi_n\rangle\langle\widehat\phi_n|$. Expanding $\mathbf V_n(t+\mathrm dt,t)=\mathbf 1+ \mathrm dt\,\mathbf\Gamma_n+O(\mathrm dt^2)$ then gives both virtual terms at $n$~\cite{quantumjumps}.

For the MPS benchmark in Appendix~\ref{app:mps-grid} we hold $R_n(t)$ fixed over a substep of length $b$ and draw $\tau=-\ln u/R_n(t)$. Unless the emission terminates the history, we evolve virtually for $\delta=\min(\tau,b)$. For $\mathbf H_n=0$ we approximate Eq.~\eqref{eq:colour-propagator} by the first-order product of colour exchanges in Eq.~\eqref{eq:gamma},
\begin{equation}
 \mathbf V_n(t+\delta,t)=
 \prod_{i<j}\exp\!\left[\delta\,\Omega_{ij}\,
 \mathbf T_i\!\cdot\!\mathbf T_j\right]+O(\delta^2)~.
 \label{eq:virtual-sweep}
\end{equation}
For $\tau\ge b$ we update the rate and repeat. For a nonterminal emission at $\tau<b$ we sample $(k,\lambda)$ on the evolved state and apply $\mathbf E_{n+1}$ as in Eq.~\eqref{eq:mps-step}. Projection during a virtual interval can reduce the norm even in the absence of radiation. Integrating the physical rate on the normalised approximate state excludes this numerical loss, though errors in the state still affect $R_n$. The hemisphere showers in Appendix~\ref{sec:sm-hemisphere} evolve exactly between jumps.


\section{Real and virtual colour exchange across a bond}
\label{sm:rank}

Across a bond the normalised ket has the Schmidt decomposition $\sum_{\alpha=1}^{\chi}s_\alpha|L_\alpha\rangle|R_\alpha\rangle$ with $s_\alpha>0$ and orthonormal states on each side. A trajectory carries $\chi$ components across the bond, whereas the projector pairs every ket component with every bra component. Grouping the two indices of each parton gives $\chi^2$ independent products of left and right operators.

For a jump at fixed momentum and polarisation we split the current into ${\mathbf Q}_X^a=\sum_{i\in X}j_i^\lambda {\mathbf T}_i^a$ for $X=L,R$. With the gluon on the right, all emissions from $R$ enter $\mathbf {\mathbf E}_R=\sum_a {\mathbf Q}_R^a\otimes|a\rangle_g$, giving 
\begin{equation}
 \mathbf E_n=\mathbf 1_L\otimes\mathbf E_R+ \sum_a Q_L^a\otimes(\mathbf 1_R\otimes|a\rangle_g)~.
 \label{eq:cut}
\end{equation} 
Each of the $1+d_A$ terms maps a product state to a product state, where in the decomposition above we add the gluon state always to the state right of the cut. The first term therefore independently evolves the right subsystem, while the second term encodes correlations with the left system. Applying this count to every Schmidt component gives Eq.~\eqref{eq:bound}. For either bond beside an interior insertion, deleting the gluon identifies the parent cut. At an outer boundary the parent rank is one.

To append a gluon, pass an auxiliary index along the chain from an initial value of zero. At each site the identity preserves the index and $j_i^\lambda {\mathbf T}_i^a$ changes zero to $a$. Requiring a nonzero index for the final $|a\rangle_g$ selects paths with exactly one emission vertex. Contracting the index sums them coherently, after which a common permutation can move the gluon to any site.

Consider now virtual exchange with ${\mathbf H}_n=0$. Replacing the polarisation vector by $k$ in Eq.~\eqref{eq:current} gives zero on a singlet since $\sum_i{\mathbf T}_i^a|\psi\rangle=0$. The polarisation sum therefore reduces to $-\eta^{\mu\nu}$ with metric $(+,-,-,-)$. For massless legs the diagonal terms vanish and the two orderings of each pair cancel the factor of $1/2$ in ${\mathbf \Gamma}_n$, giving
\begin{align}
 {\mathbf \Gamma}_n&=\sum_{i<j}\Omega_{ij}\,{\mathbf T}_i\!\cdot {\mathbf T}_j~,\qquad
 {\mathbf T}_i\!\cdot {\mathbf T}_j=\sum_a {\mathbf T}_i^a {\mathbf T}_j^a~,\nonumber\\
 \Omega_{ij}&=\int\mathrm d\Pi_t(k)\,
 \frac{q_i\cdot q_j}{(q_i\cdot k)(q_j\cdot k)}~.
 \label{eq:gamma}
\end{align}
Only the variation of these weights across the cut can increase the rank. Writing ${\mathbf T}_X=\sum_{i\in X}{\mathbf T}_i$, we have ${\mathbf T}_L=-{\mathbf T}_R$ on a global singlet. The cross terms with $\Omega_{ij}=u_i+v_j$ thus reduce to
\begin{equation}
 -\sum_{i\in L}u_i {\mathbf T}_i\!\cdot {\mathbf T}_L
 -\sum_{j\in R}v_j {\mathbf T}_j\!\cdot {\mathbf T}_R .
\end{equation}
Each sum is a colour scalar acting within one block. If the weights remain additive throughout a finite regulated interval, the propagator factorises into two invertible maps. These can redistribute the Schmidt weights while preserving the rank.

Subtracting the additive part fixed by reference legs $i_0\in L$ and $j_0\in R$ leaves $\Omega_{ij}-\Omega_{ij_0}-\Omega_{i_0j}+\Omega_{i_0j_0}$, the functional form of a `ring' which is genuinely of subleading-$N$ nature. For two singlet pairs $(12)$ and $(34)$ the sole independent difference $\Delta=\Omega_{13}-\Omega_{14}-\Omega_{23}+\Omega_{24}$ multiplies ${\mathbf T}_1\!\cdot {\mathbf T}_3$ on the initial product. The transition to two adjoints coupled to a singlet has norm $\sqrt{d_A}|\Delta|/(2N_c)$.


\section{Polarisation and site placement}
\label{sm:basis}

At fixed parent and $k$, a polarisation basis formed by the columns $e_r$ of a unitary matrix $U$ gives currents $\mathbf E'_r=\sum_\lambda U_{\lambda r}^*\mathbf E_{n+1}(k,\lambda)$. Summing over $r$ removes $U$ from the gain in Eq.~\eqref{eq:polarised_evolution} and from $K_n$ for untruncated daughters in a common site order. We may thus adapt the basis to each parent for spin-insensitive evolution and measurements.

For a singlet dipole $X$, write the transverse current as $(v_X)_\lambda=j_{q_X}^\lambda-j_{\bar q_X}^\lambda$. The two dipoles in Fig.~\ref{fig:chain} contribute orthogonal states to outcome $r$, with squared norms $C_F w_{Xr}$, where $w_{Xr}=|e_r^\dagger v_X|^2$ and $C_F=d_A/(2N_c)$. Across $L|Rg$, emission by $R$ leaves $L$ a singlet, whereas emission by $L$ gives $d_A$ orthogonal adjoint components of equal norm. For $w_r=w_{Lr}+w_{Rr}>0$ the squared Schmidt coefficients are
\begin{equation}
 \frac{w_{Rr}}{w_r}\quad\text{(once)}~,\qquad \frac{w_{Lr}}{d_Aw_r}\quad\text{($d_A$ times)}~.
\end{equation} 
Exchanging $L$ and $R$ gives the other placement. To retain the greatest weight at rank one we put the gluon with the dipole of larger $w_{Xr}$. Averaging with probabilities $p_r=w_r/w_{\rm tot}$, where $w_{\rm tot}=\|v_L\|^2+\|v_R\|^2$, gives a mean loss $\sum_r\min(w_{Lr},w_{Rr})/w_{\rm tot}$.

The smaller the overlap of the two intensity distributions, the less we discard. Since $w_{Lr}-w_{Rr}=e_r^\dagger B e_r$ with $B=v_Lv_L^\dagger-v_Rv_R^\dagger$, we maximise $\sum_r|e_r^\dagger B e_r|$. The triangle inequality bounds this sum by the trace norm of $B$, the sum of the absolute values of its eigenvalues~\cite{helstrom}. The eigenbasis attains the bound, giving
\begin{equation}
 \overline\epsilon_{\rm opt}
 =\tfrac12\left(1-\sqrt{1-4|v_L^\dagger v_R|^2/w_{\rm tot}^2}\right)~.
 \label{eq:pol-optimum}
\end{equation}
For real currents of equal strength at relative angle $\theta$, $2|v_L^\dagger v_R|/w_{\rm tot}=|\cos\theta|$. At $45^\circ$ the mean loss falls from $50\%$ for circular helicities to $14.64\%$.

With more partons a placement that favours one bond can increase the loss on another. We therefore minimise the largest loss over all bonds for each outcome. Let $s_{b,\alpha}(r,m)$ be the decreasing Schmidt coefficients on bond $b$ of the normalised untruncated daughter for outcome $r$ and position $m$. The probability $p_r$ is the squared branch norm divided by the sum of both squared norms. Averaging over outcomes gives the criterion
\begin{equation}
 F_\chi(U)=\sum_{r:p_r>0}p_r\min_m\max_b
                \sum_{\alpha>\chi}s_{b,\alpha}^2(r,m)~.
 \label{eq:policy-score}
\end{equation} 
Before the compression sweep we choose the trial basis with the smallest $F_\chi$ and the corresponding position for each outcome. During the sweep we can keep degenerate Schmidt values together to preserve complete colour multiplets~\cite{weichselbaum}.


\section{Soft radiation outside four jets}
\label{sec:sm-fourjet}

All three predictions in Fig.~\ref{fig:signal} use the same Born weights. We sample massless $e^+e^-\to\gamma^*\to q\bar qg_1g_2$ uniformly in four-body phase space at centre-of-mass energy $Q$. Of 131\,072 configurations, 20\,110 satisfy the Durham criterion~\cite{durham} $2\min(E_i^2,E_j^2)(1-\cos\theta_{ij})/Q^2>0.03$ for every pair.

The gluons can occur in either order along the quark line. The corresponding colour tensors, $T^{a_1}T^{a_2}$ and $T^{a_2}T^{a_1}$, have squared norms $16/3$ and overlap $-2/3$. Contracting this Gram matrix with the spin density of the two partial amplitudes gives the Born weight, including interference. After removing one overall factor, our weights agree with MadGraph5\_aMC@NLO~\cite{mg5} to $1.2\times10^{-13}$ in relative terms on 512 additional points.

For a soft gluon along $\hat k$, write $d_i=1-\hat p_i\cdot\hat k$, $d_{ij}=1-\hat p_i\cdot\hat p_j$ and $w_{ij}=d_{ij}/(d_i d_j)$. With the coupling and energy logarithm removed, the exact rate per $\mathrm d\Omega/(4\pi)$ is $-2\sum_{i<j}\langle T_i\cdot T_j\rangle w_{ij}$. To remove interference between strings, we average the exact rates of the individual normalised strings with probabilities proportional to the spin sums of $|A_\sigma|^2$ for each ordering $\sigma$. The planar model uses the same probabilities and allows only neighbouring legs to radiate as a pair. We assign each edge the rate
\begin{equation}
 w_{ij}\frac{c_i d_j^a+c_j d_i^a}{d_i^a+d_j^a}~,\qquad
 c_q=c_{\bar q}=2C_F,\quad c_g=C_A=3~.
 \label{eq:sm-edge}
\end{equation}
As $d_i\to0$, the coefficient of $w_{ij}$ tends to $c_i$ for any $a>0$. Raising $a$ from the value 1 used in Fig.~\ref{fig:signal} to 2 therefore preserves the collinear colour factors while changing the radiation at wide angles. The shifts in the quark-pair and gluon-pair caps, $(-3.881\pm0.046)\%$ and $(+1.519\pm0.012)\%$, retain their signs.

All three calculations use the same 128 uniform directions per accepted event, excluding $\hat p_i\cdot\hat k>0.95$ for any leg. The paired jackknife omits each of 128 independent hard-event batches and its angular draws in turn. Measuring these caps would require a jet-flavour definition and an infrared-safe observable.


\paragraph{First emission outside the jets.} 

The suppression in Fig.~\ref{fig:signal} motivates the choice of the quark-pair cap. For each of 4961 further accepted events we randomly rotate a 256-point Fibonacci grid and impose $d_i>0.01$ for every leg in both real and virtual terms. We use importance sampling for up to three emissions inside the cones and integrate the time of the first emission outside analytically.

We require the first gluon outside the jets to enter the cap within four emissions. At $t_{\max}=0.03$, common hard weights and angular draws give probabilities of $0.01831\pm0.00022$ in full colour and $0.01930\pm0.00022$ in the $a=1$ planar model. Only histories with four in-cone emissions remain unresolved. Assigning them all to the cap in one calculation and none in the other, then reversing the assignments, bounds the inclusive relative shift between $(-7.33\pm0.14)\%$ and $(-2.72\pm0.17)\%$. Lowering the threshold on $d_i$ to $0.005$ leaves a similar shift of $(-5.04\pm0.11)\%$ through four emissions. The larger probability of four in-cone emissions widens the inclusive interval to include zero.

Separating the full-colour probability at $d_i>0.01$ according to the position of the first out-of-cone gluon gives $0.015138$, $0.002772$, $0.000367$ and $0.0000364$ for the first through fourth emissions, respectively. We divide the sum of the last three contributions by the total, omitting one common hard-event batch at a time to estimate the uncertainty on this fraction.


\paragraph{Compressing the colour state.}
On 1277 further accepted hard events we decompose the hard density into pure states and sum over both polarisation branches at each insertion. With sites ordered as $q,\bar q,g_1,g_2,\ldots$, a Schmidt sweep retains the multiplets of largest total weight on each bond. Among circular polarisations and two linear bases $45^\circ$ apart we minimise the sum of discarded squared norms over both branches and the entire sweep, then restore each branch norm. This differs from the worst-bond criterion in Eq.~\eqref{eq:policy-score}.

For each representation the number of Schmidt multiplets cannot exceed the smaller of the two multiplicities across a bond. Summing over representations and maximising over bonds gives bounds of 6, 7 and 29 after one, two and three insertions. Only the third can require more than eight multiplets. The exact and eight-multiplet probabilities are $0.018652$ and $0.018655$, each with standard error $0.00040$. The times of $6.09$ and $13.04$~ms per accepted hard event include sampling and virtual evolution and exclude operator setup and file output. Paired jackknife errors use 64 independent hard-event batches each for the nominal grid and the compression test, and 48 batches with 3714 accepted events for the lower threshold.

On the compression sample, the fourth emission supplies only $(0.196\pm0.014)\%$ of the full-colour probability for the cap. Keeping eight multiplets increases this contribution by $(6.60\pm0.80)\%$. Its small weight explains the much smaller shift in the sum over all four emissions.


\paragraph{Direct generation.}
As an independent check, we draw emission times and directions from the evolving state, sampling the polarisation whenever the shower continues. With the same Born weighting and four-emission limit, two independent runs of 31\,296 and 117\,624 histories give $0.02126\pm0.00083$ and $0.01749\pm0.00055$ for exact colour. The first exceeds the importance-sampling estimate by 3.4 combined standard errors. Combining both runs for each prescription over 5879 hard configurations gives $0.01814\pm0.00051$ for exact colour and $0.01815\pm0.00051$ for eight multiplets, grouping showers from each event in the jackknife. In the larger run, replacing the first-emission contribution by its conditional expectation on the same events and grids more than halves the statistical error. The exact-colour estimate becomes $0.01837\pm0.00024$, in agreement with the integral.


\section{Site order and radiation}
\label{sec:sm-orders}

All six-emission geometries share 24 independent sets of uniform azimuths and linear polarisation angles. Starting from a back-to-back $q\bar q$ singlet, we place the $j$th gluon in each jet at polar angle $0.85\,r^{j-1}$ radians from its axis. In the two-jet sample odd emissions approach the antiquark and even emissions the quark, with $r=0.6$ on each side. Inserting every gluon beside the antiquark gives $q,g_1,g_2,g_3,g_4,g_5,g_6,\bar q$. Inserting each beside its jet's endpoint gives $q,g_6,g_4,g_2,g_1,g_3,g_5,\bar q$. Both orders retain the coherent sum over all emitters. 

The Schmidt sweep starts at the end opposite the insertion. We record the squared norm before truncating and normalising each daughter. Equal singular values stay together even if the leading group exceeds the target. For both orderings at $\chi=32$ the maximum relative error in $W$ through four emissions is $3.6\times10^{-15}$ against the exact contraction of all open strings with their finite-colour Gram matrix. After six emissions, jet ordering raises the fraction of weights within $1\%$ of the exact result from $2/24$ to $18/24$ and reduces the 90th percentile of the absolute relative error from $54.01\%$ to $2.49\%$.


\paragraph{Cancellations in the weight.}
For the prescribed $i$th gluon let $\delta_i=R_i^{\rm MPS}/R_i^{\rm ex}-1$. Since the first four rates are exact to roundoff, $1+\delta W_6=W_6^{\rm MPS}/W_6^{\rm ex}=(1+\delta_5)(1+\delta_6)$. In both histories in Table~\ref{tab:compensation}, jet ordering reduces $|\delta_5|$ and $|\delta_6|$. For the history marked by squares, the errors still have opposite signs but cancel less closely. For the one marked by circles, the cancellation disappears altogether.

\begin{table}[htbp]
\begin{ruledtabular}
\begin{tabular}{llrrrr}
Marker & Order & $\delta_5$ & $\delta_6$ & $\delta W_6$ & $\mathcal F_5$\\
\hline
Circles & Time & $-20.093$ & $+25.108$ & $-0.030$ & $28.16$\\
        & Jet  & $-2.780$ & $-5.415$ & $-8.045$ & $85.03$\\
Squares & Time & $+1.279$ & $-1.663$ & $-0.405$ & $46.77$\\
        & Jet  & $+0.103$ & $-0.556$ & $-0.453$ & $96.47$\\
\end{tabular}
\end{ruledtabular}
\caption{Signed relative errors and five-emission fidelities for the two marked histories of Fig.~\ref{fig:geometry}, in percent.}
\label{tab:compensation}
\end{table}

To compute $\mathcal F_5=|\langle\psi_5^{\rm ex}|\psi_5^{\rm MPS}\rangle|^2$ we apply the current directly to the full colour tensor and compare the two normalised states in a common parton order. The median fidelity rises from $46.94\%$ to $97.06\%$.

\begin{figure*}[tp]
\centering
\includegraphics[width=.90\textwidth]{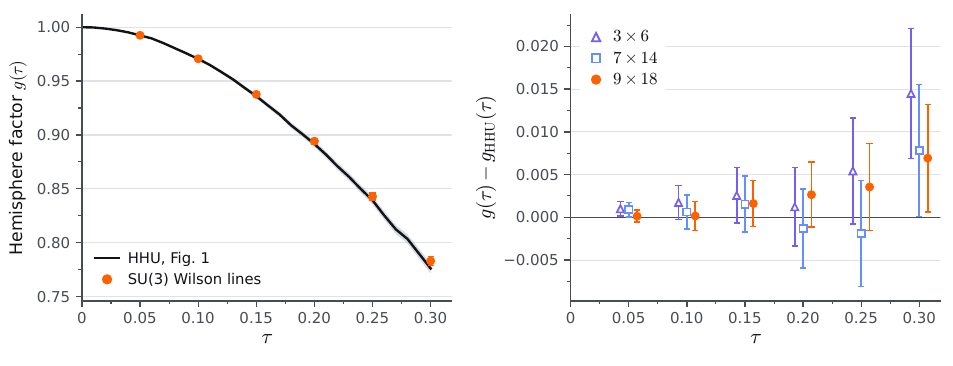}
\caption{Hemisphere non-global factor from Wilson-line evolution. Left, our calculation and the digitised result of Hagiwara, Hatta and Ueda (HHU)~\cite{hemisphere}. Right, $g-g_{\rm HHU}$ for three angular grids. Both coarser grids use 1536 paths and $\Delta\tau=0.005$. Bars combine the two statistical errors in quadrature. Points at different times share paths.}
\label{fig:wilson}
\end{figure*}


\paragraph{Radiation from a single jet.}
Each seven-emission sample comprises 24 histories with uniform linear polarisation angles. Wide-angle emissions are uniform subject to $\hat p_i\cdot\hat k<0.90$ for every existing parton. In the other sample the gluons approach the antiquark with $r=0.3$ and uniform azimuths. For the eighth gluon both string models use the exact partial amplitudes and original endpoints.

From the pair correlators we obtain the approximate and exact polarisation-summed rates $\mathcal R$ and $\mathcal R_{\rm ex}$. Of 4096 scrambled Sobol directions we retain those passing the wide-angle cut and sum with equal weights,
\begin{equation}
 D=\frac{\sum_{\hat k}|\mathcal R(\hat k)-\mathcal R_{\rm ex}(\hat k)|}
         {\sum_{\hat k}\mathcal R_{\rm ex}(\hat k)} .
\end{equation}
For the MPS at $\chi=32$, the 90th percentile of $D$ across histories is $0.734\%$ and the maximum is $1.92\%$. Refining the grid to 16\,384 directions changes $D$ by at most $0.0030$ percentage points. To isolate the shape of the distribution we normalise each spectrum to unit integral. The median total variation distance is then $0.0338\%$ for the MPS at $\chi=32$ and $1.54\%$ for the planar model.


\section{Compression at and between jumps}
\label{sec:sm-replay}

All prescriptions follow directions drawn from exact evolution. Real and virtual terms share 160 equal-weight Fibonacci directions with $\hat p_i\cdot\hat k<0.92$ required for every leg. Between jumps we apply $\exp(-\Delta t\,K_n/2)$ with $\Delta t=0.035$ and no Coulomb phase. After each interval and jump we compress the colour tensor and restore each branch norm. We combine polarisations with their squared-norm weights and evaluate $D$ on a separate 257-direction sphere with the same cut.

For two singlet dipoles, 12 histories at each initial current angle ($45^\circ$ and $90^\circ$) begin with a gluon along $+z$, followed by two sampled directions. At each jump the original dipole currents determine the linear basis. With each gluon appended at the chain end, $\langle D\rangle$ after three emissions at $\chi=32$ is $(10.56\pm1.21)\%$ for circular and $(11.61\pm1.34)\%$ for linear polarisations. The linear basis helps when we place the gluon beside the quark of the dipole with the larger projected intensity. The respective errors then fall to $(4.82\pm0.61)\%$ and $(1.17\pm0.15)\%$. Standard errors use the variation among histories within each initial geometry.

For the four-jet test we draw 16 independent configurations uniformly from the selected phase space of Appendix~\ref{sec:sm-fourjet}. Each enters with equal weight and its unit-trace tree-level colour density. For each polarisation outcome we try the chain end and both positions beside the nearest angular neighbour. We minimise Eq.~\eqref{eq:policy-score} over circular polarisations and four linear bases separated by $\pi/8$. Errors on means and paired differences use the 16 independent histories. At $\chi=96$ the largest retained rank is 72 and all prescriptions recover the reference to roundoff.


\section{Radiation between hemispheres}
\label{sec:sm-hemisphere}

\begin{figure*}[tp]
\centering
\includegraphics[width=.88\textwidth]{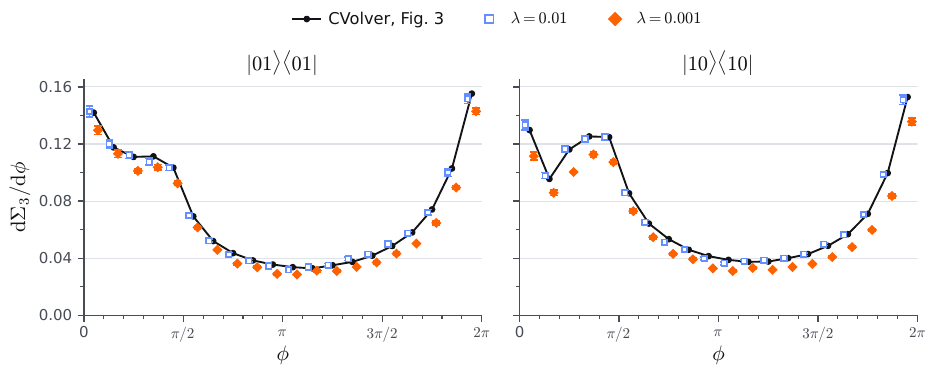}
\caption{Azimuth of the hardest gluon outside four cones in events
with three resolved emissions for the two diagonal colour inputs.
Black points trace Fig.~3 of Ref.~\cite{cvolver}, which quotes
no bin errors. Our density evolution (coloured points, one
integration standard error) shows how lowering the pairwise
cutoff reduces both exclusive yields.}
\label{fig:sm-cvolver}
\end{figure*}


\paragraph{A veto on generated emissions.} 
A gluon in the left hemisphere can radiate into the right. To isolate this effect we divide the probability of no resolved emission on the right by $\exp(-R_{0,R}\tau)$, the survival probability of the original back-to-back $q\bar q$ singlet alone. This ratio is the non-global factor $g(\tau)$.

Compression can change the histories themselves. Each shower samples continuous emission times from the survival probability and directions and linear polarisations from the colour state. Both showers and $R_{0,R}$ use 48 antipodally paired directions with the cut of Appendix~\ref{sec:sm-replay}. Evolution in the regulated singlet spaces is exact between jumps. We compress only after real emissions, ordering gluons by emission time between quark and antiquark.

A fifth left-hemisphere emission before the veto and before $\tau$ leaves the outcome undecided. Counting all such histories as failures and then as successes brackets $g$. At $\tau=0.125$ the endpoints are $0.9725\pm0.0036$ and $0.9754\pm0.0037$ for exact colour. At $\chi=16$ both move down slightly, to $0.9716\pm0.0037$ and $0.9746\pm0.0037$. We obtain standard errors on the endpoints and their paired shifts from 32 independent batches of 2048 histories, using common random numbers for the two showers.


\paragraph{The continuum expansion.}
The common grid isolates the effect of compression. Its angular resolution matters already at order $\tau^2$, where the coefficient is $-2.020$ compared with $-\pi^2/3$ in the continuum. For a hemisphere of mass $M_{\rm hem}$ and fixed coupling, let $\tau=(\alpha_s/\pi)\ln(Q^2/M_{\rm hem}^2)$. We calculate the coefficients of $g=1+\sum_{m\geq2}c_m\tau^m$ through four loops by integrating the exact colour density in the continuum.

Stereographic projection maps the unmeasured hemisphere to $|z|<1$ and the hard directions to zero and infinity. Subtracting the primary radiator leaves the exterior loss operator $-\sum_{i,j\ne\infty}\ln|1-z_i^*z_j|\,T_i\cdot T_j$. At the last ordered scale the real and virtual terms inside the disc cancel under the trace, leaving at most three disc integrations. At four loops the two contributions $-5.092(20)$ and $+4.69005(8)$ nearly cancel. Retaining their covariance gives $c_4=-0.402\pm0.020$, in agreement with $-17\zeta(4)/48=-0.38332$~\cite{fourloop}. All four colour coefficients through this order agree with the analytic values within $1.8$ standard errors, estimated from 24 independently scrambled Sobol nets of $2^{19}$ points each.


\paragraph{Resummed hemisphere mass.} 
For an independent all-orders calculation of $g$ we evolve $\mathrm{SU}(3)$ Wilson lines following Eqs.~(21)--(23) of Ref.~\cite{hemisphere}. Figure~\ref{fig:wilson} compares angular grids. With $9\times18$ midpoint cells in $\cos\theta$ and $\phi$ per hemisphere and $\Delta\tau=0.0025$, 3072 independent paths give $g(0.30)=0.7830\pm0.0042$, consistent with $0.7761\pm0.0047$ read from Fig.~1 of Ref.~\cite{hemisphere}.


\section{Comparison with CVolver}
\label{sec:sm-cvolver}

In the fixed geometry of Ref.~\cite{cvolver} two quark pairs admit direct and crossed colour contractions $|01\rangle$ and $|10\rangle$, each of squared norm 9 and with overlap 3. To study their interference we evolve the two diagonal outer products and the Hermitian combination $(|01\rangle\langle10|+|10\rangle\langle01|)/2$ separately in an orthonormal multiplet basis~\cite{chargeishvili}. The last term isolates interference and admits no decomposition into a positive mixture of states.

With $Q$ the upper soft scale, we require exactly three energy-ordered emissions above $0.1Q$. The hardest gluon outside the four cones of half-angle $\arccos 0.95$ must have energy below $0.3Q$. We set $\alpha_s=0.118$, omit Coulomb exchange and exponentiate the virtual generator in all four intervals. Following Ref.~\cite{torrethesis}, we impose a cutoff $\lambda$ on each antenna $ij$, retaining it when $\min(d_i/d_j,d_j/d_i)>\lambda/d_{ij}$ and using its integral $\max[0,\ln(d_{ij}/\lambda)]$ in the virtual operator.

Even a positive initial density can then acquire a negative eigenvalue. For $|01\rangle\langle01|/9$ and a first gluon at $(\theta,\phi)=(110^\circ,10^\circ)$, the cutoff $\lambda=0.01$ keeps five of the six dipoles. The smallest eigenvalue of the daughter density is $-11.48$ after removing the coupling and phase-space measure. A common cut $\min_i d_i>0.01$ gives a positive semidefinite daughter with precisely the same trace, $168.41$. The trace alone would miss the loss of positivity. For this comparison we therefore evolve the density directly.

At $\lambda=0.01$ the integrated diagonal yields in Fig.~\ref{fig:sm-cvolver} are $0.4517\pm0.0018$ and $0.4731\pm0.0016$, close to the values $0.4536$ and $0.4738$ read from the published curves. The exclusive multiplicity depends on which emissions we resolve. Lowering the cutoff to $0.001$ reduces the yields to $0.4080\pm0.0017$ and $0.4065\pm0.0015$.

The angular asymmetry also tests the interference term. At $\lambda=0.01$, within $0<\cos\theta<0.8$, the fractions of each yield at $\cos\phi>0$ are $0.707\pm0.003$ and $0.642\pm0.004$ for the diagonal terms and $0.753\pm0.004$ for the interference. The digitised values are $0.710$, $0.639$ and $0.752$, respectively. We retain correlations between bins when estimating standard errors from 16 independently scrambled Sobol nets of $2^{15}$ points each.


\section{High multiplicities}
\label{supp:cost}


\paragraph{Seven real emissions.}
Seven gluons and a hard $q\bar q$ pair span 4300 singlets. For the 24 wide-angle histories of Appendix~\ref{sec:sm-orders}, exact evolution takes a median $3.57$~ms with precomputed emission and recoupling coefficients from OrthoBase 2.0.0~\cite{chargeishvili}. Contracting the $7!$ open strings with their full colour metric takes $7.79$~ms. The weights agree to $6\times10^{-15}$ in relative terms. Setup takes $130$~s and $0.70$~s, respectively. The dense MPS takes $899$~ms at $\chi=32$.

Times cover all real insertions from the hard singlet, excluding event generation, virtual intervals and subsequent radiation. Each process uses one numerical thread pinned to an AMD EPYC 9V74 logical CPU on a shared machine.

\begin{table}[htbp]
\begin{ruledtabular}
\begin{tabular}{rrrrrr}
$n$ & $\chi$ & Exact [s] & MPS [s] & $|\delta W|$ [\%] & $|\delta R|$ [\%]\\
\hline
15 & 128 & 11.0 & 27.1 & 1.21  & 6.35\\
   & 256 &      & 180  & 0.322 & 3.52\\
16 & 128 & 83.7 & 36.8 & 0.842 & 7.69--7.71\\
   & 256 &      & 226  & 0.280 & 4.61--4.63\\
17 & 128 & 862  & 44.3 & 1.65  & 7.69--7.73\\
   & 256 &      & 278  & 0.364 & 5.25--5.31\\
\end{tabular}
\end{ruledtabular}
\caption{Medians over six angularly ordered histories. The $n$ partons include the hard pair. Times cover all real insertions. Errors are relative to the reference weight $W$ and subsequent rate $R$. Intervals bound the effect of truncating the reference for $R$.}
\label{tab:cost}
\end{table}


\paragraph{Two jets at higher multiplicity.}
For six further histories we alternate emissions about the axes $\pm\hat z$. Gluon $j$, counting from one, lies $0.72\,(0.48)^{\lfloor(j-1)/2\rfloor}u_j$ radians from its axis, with $u_j$ uniform on $[0.8,1.18]$. Azimuths and linear polarisation angles are independently uniform.

The Cambridge/Aachen tree merges the closest directions along their bisector, with branches ordered by earliest parton label. Restricting the final order to the partons present at each step uses knowledge of later directions. For six isotropic histories with $\hat n_i\cdot\hat k<0.92$ for every existing leg, the same ordering at 15 partons and $\chi=128$ gives a median error in $W$ of $30.8\%$, compared with $1.21\%$ for the two jets.

The crossover at 16 partons for $\chi=128$ in Table~\ref{tab:cost} depends on how we store the state. The exact calculation passes the adjoint index along the chain of coupled representations, accumulating the coherent current. To the time through 15 partons we add the times for subsequent insertions in blocks with common initial representation sequences. At 16 partons this includes writing 960\,793\,095 normalised coefficients to disk. At 17 we sum the squared norm over 6\,061\,539\,256 coefficients without storing the vector. The MPS retains each daughter and the timings include truncation and normalisation.


\paragraph{Radiation from the final state.}
To test the daughter we average the polarisation-summed rates along $(1,0,0)$ and $(-1/2,\sqrt{3}/2,0)$, removing common coupling and energy factors. The mean $R=-S'(0)$ measures how rapidly the survival probability for these directions initially falls. Through 15 partons we evaluate $R$ on the exact vector. At 16 and 17 partons we use an independent MPS in irreducible colour multiplets and bound the uncertainty due to its truncation.

Let $f$ be this normalised reference state and $x$ the exact ket divided by the accumulated approximate norm. At each step we multiply the preceding bound on $\|x-f\|$ by an upper bound on the operator norm of the current, add the discarded norm and divide by the retained norm. Sorting the real current coefficients expresses the current on a singlet as a sum of partial charges weighted by successive coefficient differences. Since complementary blocks carry opposite charges, the smaller of their maximal Casimirs bounds the squared norm of each partial charge.

Summing the squared current bounds with the angular weights gives a bound $B^2$ on $\|K\|$ for the positive rate operator $K$. With $R_f=\langle f|K|f\rangle$ and $\|x-f\|\leq\epsilon$, expanding $R=\langle x|K|x\rangle/\|x\|^2$ about $f$ gives
\begin{equation}
 |R-R_f|\leq \frac{2\epsilon\|(K-R_f)f\|+ \epsilon^2\max(R_f,B^2-R_f)}{\|x\|^2}.
 \label{eq:referr}
\end{equation}
The exact weight fixes $\|x\|^2$. To bound the residual we apply $K$ without further truncation to an auxiliary projection onto at most 180 multiplets and account for its distance from $f$. Together with $|\|x\|\sqrt{R}-\sqrt{R_f}|\leq B\epsilon$, this bounds the relative error for each history before taking medians. The intervals cover truncation alone, excluding roundoff and sampling uncertainty.

At $n=17$ and $\chi=256$, five of the six weights agree with exact colour to within $1\%$. In four of those five histories even the lower bound on the rate error exceeds $4\%$. In one case a weight error of $0.901\%$ accompanies a rate error between $9.875\%$ and $9.910\%$. An accurate weight can thus conceal a substantial change in how the daughter radiates.


\section{Generating a soft shower with a growing MPS}
\label{app:mps-grid}

The MPS method presented in this paper applies to general hard partonic configurations. As an example, here we consider the evolution of the two colour-singlet $q\bar q$ pairs used in Fig.~\ref{fig:mps-history}.

The initial state is the product of two colour singlets, with back-to-back momenta in each pair along the axes $\hat z$ and $(\sin 1.15,0,\cos 1.15)$. We take the four unit vectors along $(1,1,1)$, $(1,-1,-1)$, $(-1,1,-1)$ and $(-1,-1,1)$, in that order, and rotate them by $R_z(-11^\circ)R_y(22^\circ)R_x(18^\circ)$. Each unoccupied cell carries weight $1/4$ in both the real and virtual terms. We take ${\mathbf H}_n=0$. With the soft energy factor absorbed into $t$, the rate for a remaining cell $c$ and linear polarisation $\lambda$ is
\begin{equation}
 r_{c\lambda}(t)=\tfrac14 \big\|\mathbf E_{n+1}(\hat k_c,\lambda) |\widehat\phi_n(t)\rangle\big\|^2,\quad R_n=\sum_{c,\lambda}r_{c\lambda}~.
\end{equation}

We contract the colour correlators of the MPS and draw an exponential waiting time with rate $R_n$ at the start of each substep. We evolve up to the earlier of the proposed jump and the end of the substep, respecting the final time. A first-order product of pairwise colour exchanges implements Eq.~\eqref{eq:gamma}. Swaps bring each pair together and we truncate by singular value decomposition. If no jump occurs we recompute the rate and repeat. At a nonterminal jump we recompute $r_{c\lambda}/R_n$ on the evolved state, sample $(c,\lambda)$ and append the gluon by the coherent sum described in Appendix~\ref{sm:rank}. The compressed, normalised daughter enters the next substep. When only one cell remains, we need only sample whether it is populated before the cutoff. We record a fourth emission without constructing an eight-site state.

For the history in Fig.~\ref{fig:mps-history}(a) we use event 3 (counting from zero) with seed 1911. At the first jump we also evaluate the alternative polarisation branch. We take one transverse axis along $\hat k_2\times\hat z$ and the other along the cross product of $\hat k_2$ with the first axis. For each daughter we evaluate $\sum_\lambda r_{3\lambda}/R_5$ immediately after the jump, before further virtual evolution. The available directions are identical in the two cases.

We compare with a separate integration of the colour density in singlet spaces of dimensions $2,4,13,50$ before the four emissions. Each complete ordering has its own absorbing probability. At $t=0.1$ the probabilities for $N=0,\ldots,4$ emissions are $0.01277$, $0.25734$, $0.46145$, $0.23430$ and $0.03415$. Halving the integration step from $0.005$ to $0.0025$ changes each by less than $1.6\times10^{-6}$.
 
For nominal $\chi=24$ and $\Delta t=0.02$ the respective counts are $2,65,121,56,12$. Cell 2 is occupied in $77/256$ histories, giving $0.301\pm0.029$ compared with $0.26879$ from the density equation. At $\chi=64$ we obtain $40/128$ and $32/128$ for $\Delta t=0.02$ and $0.01$, respectively. The corresponding counts for $N\geq3$ are $46/128$ and $38/128$. The three samples start from the same random seed and we analyse them separately. The step size affects both virtual evolution and the approximation of a constant rate within a substep.

We keep numerically degenerate singular values together and monitor $\max_i|\sum_j\langle\mathbf T_i\cdot\mathbf T_j\rangle|$. The runs at $(\chi,\Delta t)=(8,0.02)$ and $(24,0.01)$ failed the singlet check at a tolerance of $3\times10^{-7}$. We quote only complete runs requiring no projection back onto the singlet space. The samples test the generation of a shower on this grid and have insufficient statistics to establish per-cent accuracy.

\end{document}